\documentclass{jpp}
\usepackage{graphicx}
\usepackage{amsmath,amssymb}
\usepackage{etoolbox}
\usepackage[hidelinks]{hyperref}

\newcommand{\bx}{\boldsymbol{x}}
\newcommand{\bT}{\boldsymbol{T}}
\newcommand{\bM}{\boldsymbol{M}}
\newcommand{\NFP}{N_{\mathrm{FP}}}
\newcommand{\Lp}{L_{\mathrm{p}}}

\shorttitle{\mbox{}}
\shortauthor{\mbox{}}

\title{Axis-following equilibria in DESC: toroidal helices and a rotational-transform surrogate}

\author{Nadav Snir\aff{1}$^{\ddagger}$, Ori Saporta-Katz\aff{1}$^{\ddagger}$,
  Nimrod Tripto\aff{1}, Doron Weinfeld\aff{1}, Ilan Be'ery\aff{1} and Yoav Shoshani\aff{1}\corresp{\email{yoav@nt-tao.com}}}

\affiliation{\aff{1}nT-Tao, Hod Hasharon, Israel\\
  $^{\ddagger}$Work carried out while at nT-Tao.}

\makeatletter
\gdef\@underjournal{}
\patchcmd{\@maketitle}{(Received xx; revised xx; accepted xx)}{}{}{\ClassError{jpp}{history patch failed}{}}
\makeatother

\begin{document}

\maketitle

\begin{abstract}
Toroidal-helix stellarators, in which a compact plasma winds around a helical magnetic axis,
obtain a large rotational transform from axis torsion. We study twisted designs, which add
rotating elliptical cross-sections and reach high transform at modest elongation. Equilibrium
codes such as VMEC and DESC represent them inefficiently: their planes of constant $\phi$ cut the
plasma obliquely, so even a circular tube with a radius of half the helical amplitude is 6 per
cent in error with five toroidal harmonics per field period. We introduce RMFEquilibrium, an
equilibrium class in DESC that builds the cross-sections in the rotation-minimizing (Bishop) frame
of a prescribed closed axis, where the same tube is a single Fourier mode. An analytic chain rule
connects it to DESC's equilibrium solver, its automatic differentiation and those objectives that
need at most second derivatives of the geometry. We also identify a pitfall of such frames: for
the standard helical axis tilted more than about $60^\circ$ from the toroidal direction, the
transform reported in the frame is too low by exactly $N_{\mathrm{FP}}$, and we show how to
correct it. A neural network trained and tested on 387 converged solves predicts the transform
from the six parameters of a design in 12 $\mu$s, for axes below this tilt. This allows fast
preconceptual scans and inverse design, with DESC used only to confirm the selected designs. All
equilibria are in vacuum; confinement quality, finite-$\beta$ stability and magnetic islands are
left for future work.
\end{abstract}

\section{Introduction}\label{sec:intro}

Stellarators confine plasma with a rotational transform $\iota$ produced by the three-dimensional
shape of the magnetic field. One classical source of transform is the torsion of the magnetic axis
\citep{mercier1964,helander2014}. Toroidal helices, in which a compact tube of nearly elliptical
cross-section winds around a strongly helical axis, exploit it directly: they reach large vacuum
transform at modest elongation, and can therefore have a good fill factor, that is, the plasma
fills a large fraction of the cross-section of the vessel around it. They are also natural
candidates for quasi-helical optimization \citep{nuhrenberg1988}.

Equilibrium codes that tie the toroidal angle to the cylindrical angle, such as VMEC
\citep{hirshman1983} and DESC \citep{dudt2020desc,panici2023desc,conlin2023desc,dudt2023desc}, are
not well suited to this geometry. DESC writes each flux surface as a Fourier--Zernike series in
cylindrical coordinates $(R,\phi,Z)$. Its cross-sections lie in planes of constant $\phi$, which
are perpendicular to the magnetic axis only where the axis runs in the toroidal direction. A
helical tube, for example, does not pass through these planes at right angles, so each plane cuts
it in an elongated oval rather than a circle, and the oval's shape and orientation change around
the torus. To describe this, many toroidal harmonics are needed for strongly helical
configurations \citep{landreman2022mapping} (figure~\ref{fig:resolution} shows this for a circular
tube around a toroidal helix); furthermore, when the tube folds back in $\phi$, as for steep,
thick tubes, no single-valued cylindrical description exists. The main costs of a poorly matched
representation are computation time, which grows with the number of modes, and resolution, since
at any affordable truncation the represented geometry is in error (\S\ref{sec:verification}). A
frame fitted to a helical equilibrium puts the geometry into few modes, and so resolves it better
at the same cost. This holds for any magnetic axis that departs from the toroidal direction, in
particular for an axis that leaves the horizontal plane and winds in three dimensions, as in the
case of a helical stellarator.

\begin{figure}
\centering
\includegraphics[width=\textwidth]{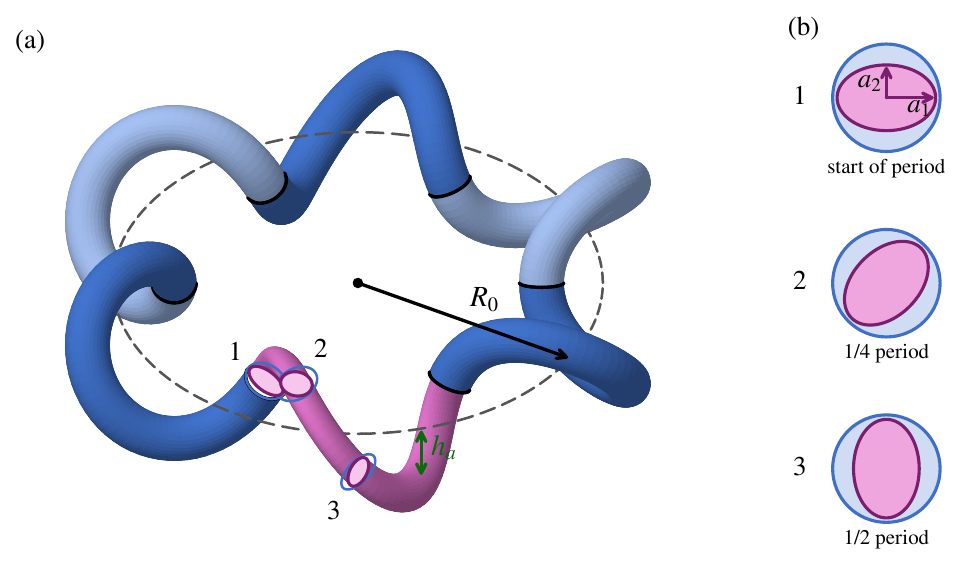}
\caption{A twisted design with $\NFP=6$, $R_0=2$\,m, $h_a=0.5$\,m ($x=1.5$), $a_1=0.165$\,m,
$a_2=0.11$\,m and $n=1$. (a) The circular vessel (blue, for illustration only); alternating shades
and black rings mark the field periods, and the dashed circle has radius $R_0$. The vessel is cut
away over one period to show the elliptical plasma (pink). (b) The three numbered cross-sections,
perpendicular to the axis, in the rotation-minimizing frame. The ellipse makes $n$ half-turns per
field period relative to the frame.}
\label{fig:design}
\end{figure}

In this work we bring an axis-following description into DESC and use it to describe \emph{twisted
designs}: stellarators whose magnetic axis is a toroidal helix and whose cross-sections are
ellipses that rotate about it (figure~\ref{fig:design}). ``Twisted'' here describes the shape of
the design and is unrelated to the twist of the frame in \S\ref{sec:geometry}. A twisted design is
fixed by six parameters: the number of field periods $\NFP$; the radius $R_0$ of the circle around
which the axis winds and the radius $h_a$ of the helix; the semi-axes $a_1\ge a_2$ of the ellipse,
whose mean $\bar a=(a_1+a_2)/2$ is the minor radius and whose ratio $a_1/a_2$ is the elongation;
and the number $n$ of half-turns the ellipse makes about the axis in each field period, relative
to the frame. The axis length $L_{\mathrm{axis}}$, the effective major radius
$L_{\mathrm{axis}}/2\pi$ and the volume $V=\pi a_1a_2L_{\mathrm{axis}}$ then follow from the
geometry alone. We build the cross-sections in the rotation-minimizing (Bishop) frame of the
prescribed closed axis. The construction applies to any closed axis that leaves the horizontal
plane; twisted designs are its simplest family.

Two related approaches describe the tube in a frame that follows its axis. GVEC solves equilibria
in a flexible axis-following ``G-frame'', of which the Bishop frame is one instance
\citep{hindenlang2025gframe}, and a development branch of DESC lets the toroidal angle differ from
$\phi$, $\omega=\phi-\zeta\neq0$ \citep{desc_generalized_toroidal}. The first is a separate code;
the second keeps the cylindrical representation and lets its cross-sections tilt. Ours works
inside DESC through its existing compute graph, so the equilibrium solver, automatic
differentiation and those objectives that need at most second derivatives of the geometry apply
unchanged.

Speed matters most early in a design. A zero-dimensional energy ledger for compact pulsed
stellarators \citep{SaportaKatz2026ClassD} judges a design from a short list of inputs, among them
the effective major radius, the minor radius and the transform at two-thirds of the minor radius,
$\iota_{2/3}$, the value that enters the ISS04 confinement scaling \citep{yamada2005iss04}. Its
high-transform classes have a helical magnetic axis, but how such configurations are produced is
outside its scope. It is not obvious which major and minor radii, and hence which plasma volume,
can be realized with a given transform. The ledger needs this answer for every candidate it scans,
and a GPU equilibrium solve per candidate is too slow. Cheap solves in the new frame provide the
data for a surrogate that returns the transform in microseconds.

Our contributions are:
\begin{enumerate}
\item an equilibrium class, \texttt{RMFEquilibrium}, whose unknowns are displacements in the
rotation-minimizing frame of the axis, stored in DESC's own Fourier--Zernike arrays and mapped to
DESC's cylindrical quantities, to second order, by a closed-form chain rule (\S\ref{sec:geometry},
\S\ref{sec:implementation});
\item a pitfall of axis-following frames: for the standard helical axis, once the axis is tilted
more than about $60^\circ$ from the toroidal direction (pitch $x\gtrsim\sqrt3$), the transform
reported in the frame is too low by exactly $\NFP$, without warning; we explain why and how to
correct it for this axis family and handedness (\S\ref{sec:iota-frame});
\item tests of the implementation (\S\ref{sec:verification}): its derivatives against finite
differences, its magnetic field against DESC's, a force-balanced vacuum equilibrium with nested
surfaces, and the geometric-phase limit of the transform; and
\item a neural-network surrogate that takes the six parameters of a twisted design and returns its
vacuum $\iota_{2/3}$ in microseconds (\S\ref{sec:application}). Since the volume and effective
major radius follow from the geometry, the surrogate turns inverse design into a search: we grid
over $\NFP$ and $n$, adjust the continuous parameters until the predicted transform meets a
target, and confirm the result with one DESC solve.
\end{enumerate}

\section{Geometry of the rotation-minimizing frame}\label{sec:geometry}

\subsection{From cylindrical sections to sections around an axis}

DESC describes an equilibrium through its cross-sections in planes of constant
cylindrical angle $\phi$. The user supplies the boundary as Fourier series $R(\theta,\phi)$,
$Z(\theta,\phi)$ and a guess for the magnetic axis $R(\phi)$, $Z(\phi)$; in each plane the flux
surfaces are nested curves around the axis, and $\zeta=\phi$. The directions describing a
cross-section, $\hat{\boldsymbol e}_R$ and $\hat{\boldsymbol e}_z$, are set by the vertical axis
of the torus, whatever the shape of the magnetic axis.

\texttt{RMFEquilibrium} instead takes the cross-sections around the axis. The user supplies a
closed axis as a DESC Fourier curve $\bx_a(\phi)=R(\phi)\,\hat{\boldsymbol
e}_R(\phi)+Z(\phi)\,\hat{\boldsymbol e}_z$, with $R$ and $Z$ any single-valued functions of
$\phi$, so the axis can wind around in three dimensions, and the cross-sections lie in the planes
perpendicular to it. Throughout this work we use the standard helical axis
\begin{equation}
R(\phi)=R_0-h_a\cos(\NFP\phi),\qquad Z(\phi)=h_a\sin(\NFP\phi),
\label{eq:axis}
\end{equation}
which winds $\NFP$ times around the circle $R=R_0$, $Z=0$. It is characterized by its pitch
$x=\NFP h_a/R_0$, the tangent of the angle between the axis and the toroidal direction where
$R=R_0$ (elsewhere the tangent is $\NFP h_a/R$, so $x$ describes the tilt only on average). Let
$s$ be arc length and $\Lp$ the length of one field period. An $\NFP$-periodic axis does not
return to its starting Cartesian point after one period but to its image under the rotation
$\mathsf R_z(2\pi/\NFP)$; every closure in the construction uses this rotated point.

\subsection{What a frame does}

To describe a cross-section in the plane perpendicular to the axis, one needs two reference
directions in that plane at every point of the axis: a frame. Given unit vectors $\bM_1(s)$ and
$\bM_2(s)$ perpendicular to the unit tangent $\bT=\mathrm d\bx_a/\mathrm ds$, a flux surface is
built from its cross-sections as the tube
\begin{equation}
\bx(\rho,\theta,s)=\bx_a(s)+\xi_1(\rho,\theta,s)\,\bM_1(s)+\xi_2(\rho,\theta,s)\,\bM_2(s),
\label{eq:tube}
\end{equation}
with displacements $\xi_1$, $\xi_2$ from the axis along the two frame vectors. The frame decides
how simple a tube is to describe: a cross-section that keeps its orientation in the frame has
the same few coefficients all along the axis, while one that turns needs toroidal harmonics.

\begin{figure}
\centering
\includegraphics[width=\textwidth]{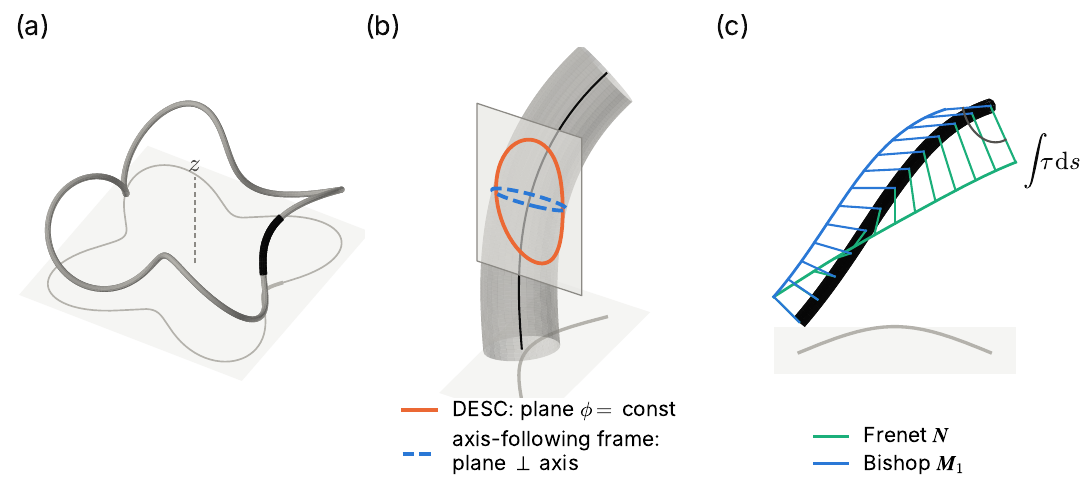}
\caption{Frames on the standard helical axis ($\NFP=4$, $x=1.2$). (a) The closed axis; the
quarter helical turn used in (b) and (c) is emphasized. (b) A circular tube cut by a plane of
constant $\phi$ (orange: DESC's cross-section, an oval) and by the plane perpendicular to
the axis (blue: a circle). (c) The Frenet normal $\boldsymbol N$ and the Bishop vector $\bM_1$
start together; $\boldsymbol N$ ends rotated by $\int\tau\,\mathrm ds$.}
\label{fig:frame}
\end{figure}

DESC's frame does not follow the axis: a plane of constant $\phi$ does not cross a helical tube
at right angles, so even a circular tube appears as a turning oval (figure~\ref{fig:frame}b). Two
frames do follow the axis. The Frenet frame
$(\bT,\boldsymbol N,\boldsymbol B)$, with curvature $\kappa$ and torsion $\tau$, obeys
$\bT'=\kappa\boldsymbol N$, $\boldsymbol N'=-\kappa\bT+\tau\boldsymbol B$,
$\boldsymbol B'=-\tau\boldsymbol N$: its normal points towards the centre of curvature and turns
about the tangent at the rate $\tau$. It is undefined where $\kappa=0$ and flips across
inflection points. The Bishop or rotation-minimizing frame $(\bT,\bM_1,\bM_2)$
\citep{bishop1975} is instead carried along the axis without turning about the tangent,
\begin{equation}
\bT'=k_1\bM_1+k_2\bM_2,\qquad \bM_1'=-k_1\bT,\qquad \bM_2'=-k_2\bT,
\label{eq:bishop}
\end{equation}
and needs only a $C^1$ tangent. Writing $\boldsymbol N=\cos\psi\,\bM_1+\sin\psi\,\bM_2$ gives
$k_1=\kappa\cos\psi$, $k_2=\kappa\sin\psi$ and $\psi'=\tau$: the Frenet frame is the Bishop frame
rotated by the accumulated torsion (figure~\ref{fig:frame}c). A cross-section that does not turn
relative to parallel transport, as field lines near the axis of a circular vacuum tube do not
(\S\ref{sec:iota-frame}), is fixed in the Bishop frame and costs no toroidal modes.

\subsection{Closing the frame with a constant twist}

Transported around a closed curve, a Bishop frame generally returns rotated about $\bT$ by an
angle $-h$, where $h$ is the holonomy angle, the twist that closes the frame; for an
$\NFP$-periodic axis we compare $\bM_1$ at $s=\Lp$ with $\mathsf R_z(2\pi/\NFP)\bM_1(0)$. Where
the Frenet frame is continuous, $h\equiv\int_0^{\Lp}\tau\,\mathrm ds \pmod{2\pi}$, and the code
takes $h\in(-\pi,\pi]$. Since the geometry must be $\NFP$-periodic, we spread $h$ as a uniform
twist $\alpha(s)=hs/\Lp$:
\begin{equation}
\tilde\bM_1=\cos\alpha\,\bM_1+\sin\alpha\,\bM_2,\qquad \tilde\bM_2=\bT\times\tilde\bM_1 .
\label{eq:twist}
\end{equation}
This Bishop frame with constant twist rate $\Omega=h/\Lp$ is the frame of
\texttt{RMFEquilibrium}; below we drop the tildes.

\subsection{The toroidal coordinate}

DESC's toroidal coordinate becomes scaled arc length within each period, $s=K\zeta$ with
$K=\Lp\NFP/2\pi$, so that \eqref{eq:tube} is written in DESC's coordinates $(\rho,\theta,\zeta)$.
The difference $\omega=\phi-\zeta$ is then a genuine function of $(\rho,\theta,\zeta)$, because
the plane spanned by $\bM_1,\bM_2$ is tilted against planes of constant $\phi$. A rotating ellipse
of semi-axes $a_1>a_2$ that makes $n$ half-turns per period relative to the frame is exact with
three modes per component: $\xi_1+\mathrm i\xi_2=\bar a\,\mathrm e^{\mathrm i\theta}+\bar
b\,\mathrm e^{\mathrm i(n\NFP\zeta-\theta)}$, with $\bar a=(a_1+a_2)/2$ and $\bar b=(a_1-a_2)/2$.

\section{Implementation in DESC}\label{sec:implementation}

\subsection{Storing the in-frame displacements}

\texttt{RMFEquilibrium} keeps DESC's Fourier--Zernike bases and coefficient arrays but
reinterprets the arrays for $R$ and $Z$ as $\xi_1$ and $\xi_2$,
\begin{equation}
\xi_i(\rho,\theta,\zeta)=\sum_{lmn}c^{(i)}_{lmn}\,\mathcal Z_l^m(\rho,\theta)\,\mathcal F^n(\zeta),
\qquad i=1,2,
\end{equation}
which leaves DESC's parameter packing, linear constraints, perturbation and continuation
untouched. At $\rho=0$ only $m=0$ terms survive, so the magnetic axis
$\bx_a+\xi_1^{(0)}\bM_1+\xi_2^{(0)}\bM_2$ moves freely during the solve; the prescribed axis and
its frame are fixed and carry no gradient.

\subsection{Chain rule to cylindrical coordinates}

DESC computes every physics quantity from $R$, $Z$, $\omega$ and their partial derivatives,
which we supply analytically. In Cartesian form, with primes denoting $\mathrm d/\mathrm ds$,
\begin{align}
\bx_\rho&=\xi_{1,\rho}\bM_1+\xi_{2,\rho}\bM_2,\qquad
\bx_\theta=\xi_{1,\theta}\bM_1+\xi_{2,\theta}\bM_2,\\
\bx_\zeta&=\xi_{1,\zeta}\bM_1+\xi_{2,\zeta}\bM_2+K\left(\bx_a'+\xi_1\bM_1'+\xi_2\bM_2'\right),
\end{align}
so only $\partial_\zeta$ sees the moving frame; second derivatives follow by the same rules.
Projecting with $R=(x^2+y^2)^{1/2}$, $\phi=\operatorname{atan2}(y,x)$ gives
\begin{equation}
R_q=\frac{xx_q+yy_q}{R},\qquad \phi_q=\frac{xy_q-yx_q}{R^2},\qquad Z_q=z_q,
\end{equation}
and the second-order analogues, with $\omega_\zeta=\phi_\zeta-1$ and all other $\omega$
derivatives equal to those of $\phi$. The frame and its derivatives come from cubic splines of
the transported frame. From the 32 cylindrical quantities supplied, DESC's unchanged code computes
the force residual, $\boldsymbol B$, $\boldsymbol J$, $|\boldsymbol B|$, $\iota$, the Mercier
criterion and the magnetic well, and automatic differentiation passes through the chain rule.
Quantities that need third derivatives of the geometry are not yet supplied
(\S\ref{sec:discussion}).

\subsection{Boundary condition and export}

The boundary is a tube surface in the same frame, with its own coefficients for $\xi_1$ and
$\xi_2$ at $\rho=1$, imposed as a linear constraint on a grid at $\rho=1$ with no cylindrical
projection. Being linear in the interior and boundary coefficients, it allows the boundary to be
optimized with DESC's proximal methods. Solved equilibria are exported to a cylindrical surface
and a VMEC file by re-gridding $\zeta$ to $\phi$.

\subsection{Relation to other axis-following formulations}

Compared with GVEC's general G-frame \citep{hindenlang2025gframe} and DESC's
\texttt{generalized-toroidal} branch \citep{desc_generalized_toroidal}, our construction is
narrower: it fixes the frame to be rotation-minimizing with spread holonomy, and it reaches
DESC's compute graph through the chain rule alone. The frame-relative transform of
\S\ref{sec:iota-frame} applies to any axis-following frame.

\section{Rotational transform measured in a frame}\label{sec:iota-frame}

For steep helical axes, the transform DESC reports in our frame is too low by exactly $\NFP$, and
nothing in the reported number shows it. This section explains why, and how to correct it.

The rotational transform counts how many times a field line goes around the magnetic axis while it
goes once around the torus. ``Around'' must be measured from some reference direction in the
cross-section. In \texttt{RMFEquilibrium} that direction is the frame vector $\bM_1$, and the
frame turns as it travels along the axis. A field line that does not turn at all therefore appears
to turn the opposite way, as a fixed object appears to turn when seen from a rotating chair. This
is harmless as long as we know how much the frame turns, and we do: one twist $h$ per field
period, added to close the frame (\S\ref{sec:geometry}).

The trouble is that a twist can be read in two ways. As on a clock, a turn of $0.6$ forward ends
in the same place as a turn of $0.4$ backward, and the code always takes the shorter one. While
the frame needs less than half a turn per period, the shorter one is the right one. For axes
tilted more than about $60^\circ$ from the toroidal direction (pitch $x\gtrsim\sqrt3$) it needs
more than half a turn, the code twists the other way, the frame gains one extra turn in every
period, and the reported transform drops by exactly $\NFP$. The rest of this section makes this
precise.

Near the axis of a circular, current-free equilibrium, field lines do not turn relative to a
parallel-transported vector, that is, to a frame that does not spin; their transform comes from
the torsion of the axis alone \citep{mercier1964}. Measured against the twisted frame they
therefore appear to turn by $-h$ per period, and over the $\NFP$ periods of a toroidal transit
\begin{equation}
\iota_{\mathrm{reported}}\approx-\frac{\NFP\,h}{2\pi},\qquad h\in(-\pi,\pi].
\label{eq:iota-frame}
\end{equation}

\begin{figure}
\centering
\includegraphics[width=0.75\textwidth]{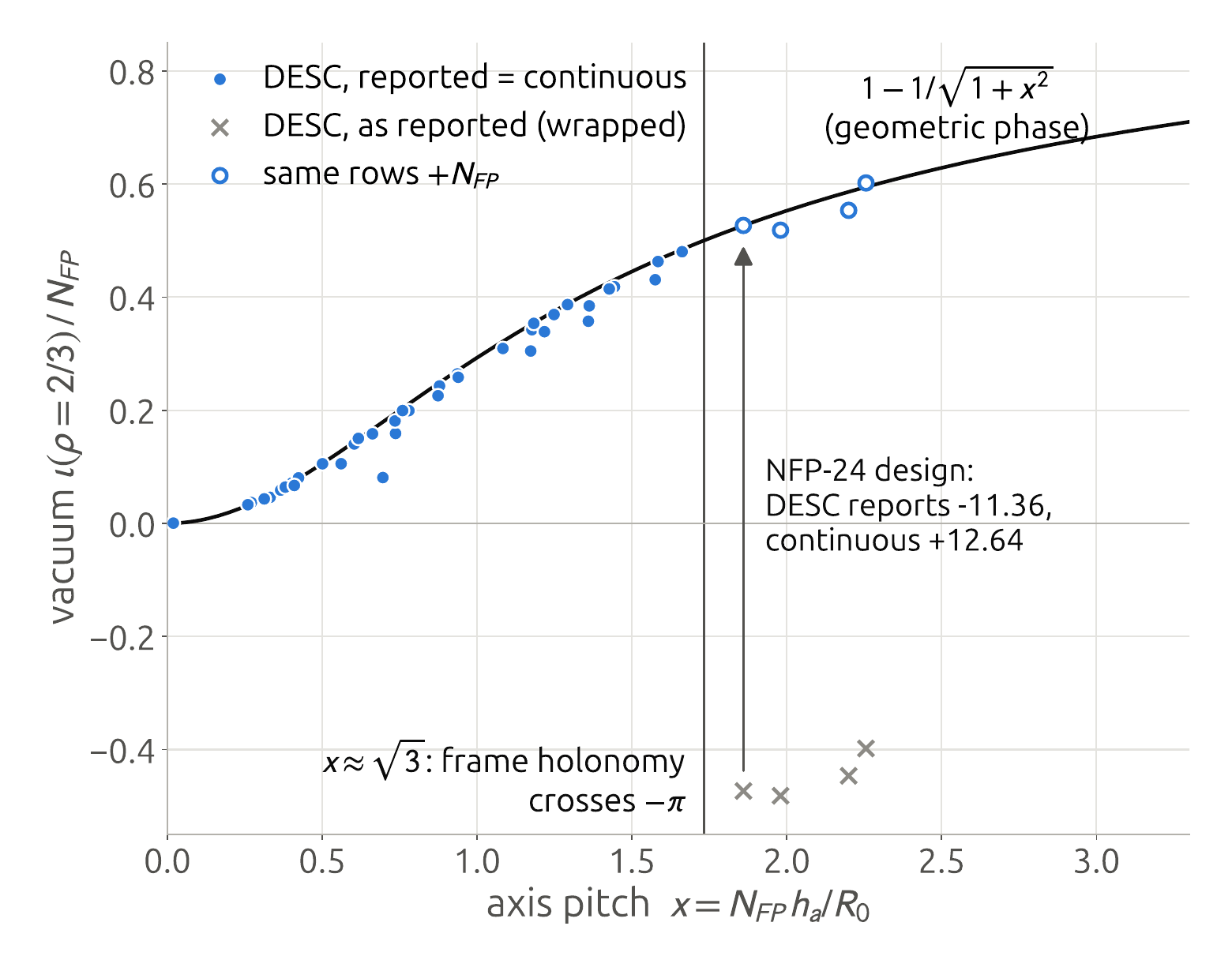}
\caption{Vacuum transform of near-circular tubes ($a_1/a_2\le1.1$) against axis pitch $x$. The
curve is the axis's geometric phase \eqref{eq:geometric-phase}; thin tubes reach it. Past
$x\approx\sqrt3$, where the axis is tilted about $60^\circ$ from the toroidal direction, the code
reports $\iota-\NFP$.}
\label{fig:wrap}
\end{figure}

For the helical axis \eqref{eq:axis}, the tangent sweeps a cone of half-angle $\arctan x$ about
the toroidal direction in each period, and a parallel-transported vector comes back rotated by
the enclosed solid angle, as in the geometric phase of a Foucault pendulum \citep{berry1984}. The
twist, followed
continuously, and the resulting transform are
\begin{equation}
h_{\mathrm{cont}}\approx-2\pi\left(1-\frac{1}{\sqrt{1+x^2}}\right),\qquad
\iota\approx c\,\NFP\left(1-\frac{1}{\sqrt{1+x^2}}\right),
\label{eq:geometric-phase}
\end{equation}
with $c=1$ for a thin circular tube. For near-circular tubes in our dataset
(figure~\ref{fig:wrap}) the fitted coefficient is $c=0.95$ over 42
configurations and $c=0.99$ for the 7 thinnest, approaching the
geometric-phase limit.

Because the code keeps $h$ in $(-\pi,\pi]$, the jump comes where the continuous twist reaches half
a turn per period. By \eqref{eq:geometric-phase} this happens where $1-1/\sqrt{1+x^2}=1/2$, that
is $\sqrt{1+x^2}=2$ and $x\approx\sqrt3$: where the axis makes an angle of about $60^\circ$ with
the toroidal direction, independently of $\NFP$. Figure~\ref{fig:wrap} shows the jump in our data.
A design at $\NFP=24$, $x=1.86$ illustrates its size: DESC reports $\iota=-11.36$, while the
continuous branch gives $12.64$.

The jump cannot be detected from the reported value, because it occurs where $h$ crosses
$\pm\pi$, not where $|\iota|$ crosses $\NFP/2$; it must be undone from the holonomy. Near-axis
theory meets the same integer ambiguity in the Frenet frame, where the transform is corrected by
the number of turns the normal vector makes around the axis \citep{landreman2018}. For this
axis family at most one wrap occurs: if the computed holonomy is positive, add $\NFP$ to the
reported transform. For non-circular cross-sections the jump is more than a relabelling, since
the same in-frame coefficients describe a cross-section that turns once more per period in the
laboratory; designs on either side of $x=\sqrt3$ are not continuations of each other. Data or
optimizations that cross $x=\sqrt3$ therefore mix two branches silently, which is why the
surrogate of \S\ref{sec:application} is restricted to $x<\sqrt3$.

\section{Verification}\label{sec:verification}

\begin{figure}
\centering
\includegraphics[width=0.75\textwidth]{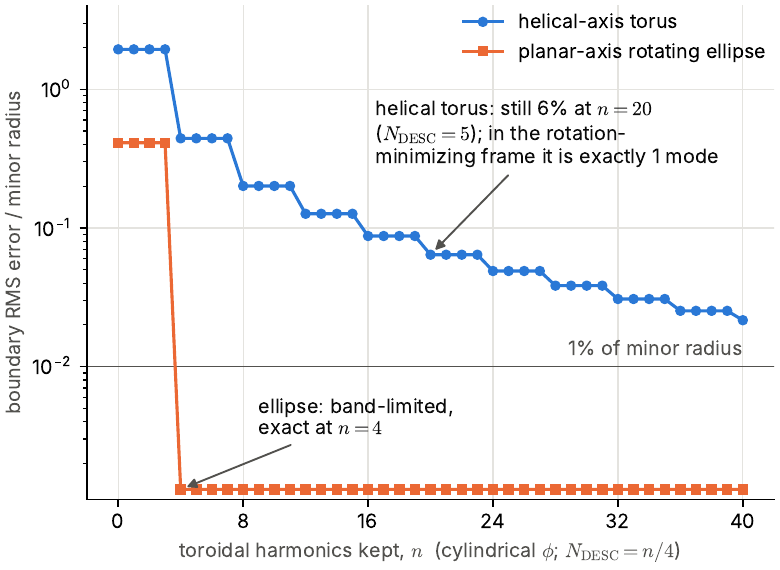}
\caption{Boundary error of a cylindrical Fourier fit against the number of toroidal harmonics
kept, for a circular tube on a helical axis and a rotating ellipse on a planar axis.}
\label{fig:resolution}
\end{figure}

The premise of the method is that a tube around a helical axis needs far fewer modes in the frame
than in cylindrical coordinates. Figure~\ref{fig:resolution} tests this on the boundary alone: we
fit the cylindrical $R$ and $Z$ of a circular tube around a helical axis ($\NFP=4$, $x=1.4$, tube
radius $0.51\,h_a$) with a Fourier series in $\phi$ and follow the error as toroidal harmonics are
added. With five harmonics per field period, the boundary is
still in error by 6\,\% of the minor radius, and with ten by 2\,\%, while in the
rotation-minimizing frame the same surface is exactly one mode. A rotating ellipse on a planar
axis, which DESC handles well, needs only a few modes in either description.

Every physical quantity DESC computes passes through the chain rule of
\S\ref{sec:implementation}, so we compare its analytic first and second derivatives of $R$, $Z$
and $\omega$ with centred finite differences of its own lower-order outputs. On three test
geometries, an $\NFP=1$ torus, an $\NFP=12$ helical axis and a
seeded $\NFP=5$ equilibrium, the two agree to 7 digits for $R_{\theta\theta}$ and
$\omega_{\theta\theta}$; the remaining differences come from the cubic-spline representation of
the frame.

As an independent check of the geometry, we compute the magnetic field of a prescribed current
potential on a tube by Biot--Savart, once through the rotation-minimizing parametrization and
once with DESC, on a torus that both can represent. The two agree for axisymmetric and
helical potentials and with net poloidal and toroidal currents.

\begin{figure}
\centering
\includegraphics[height=0.32\textwidth]{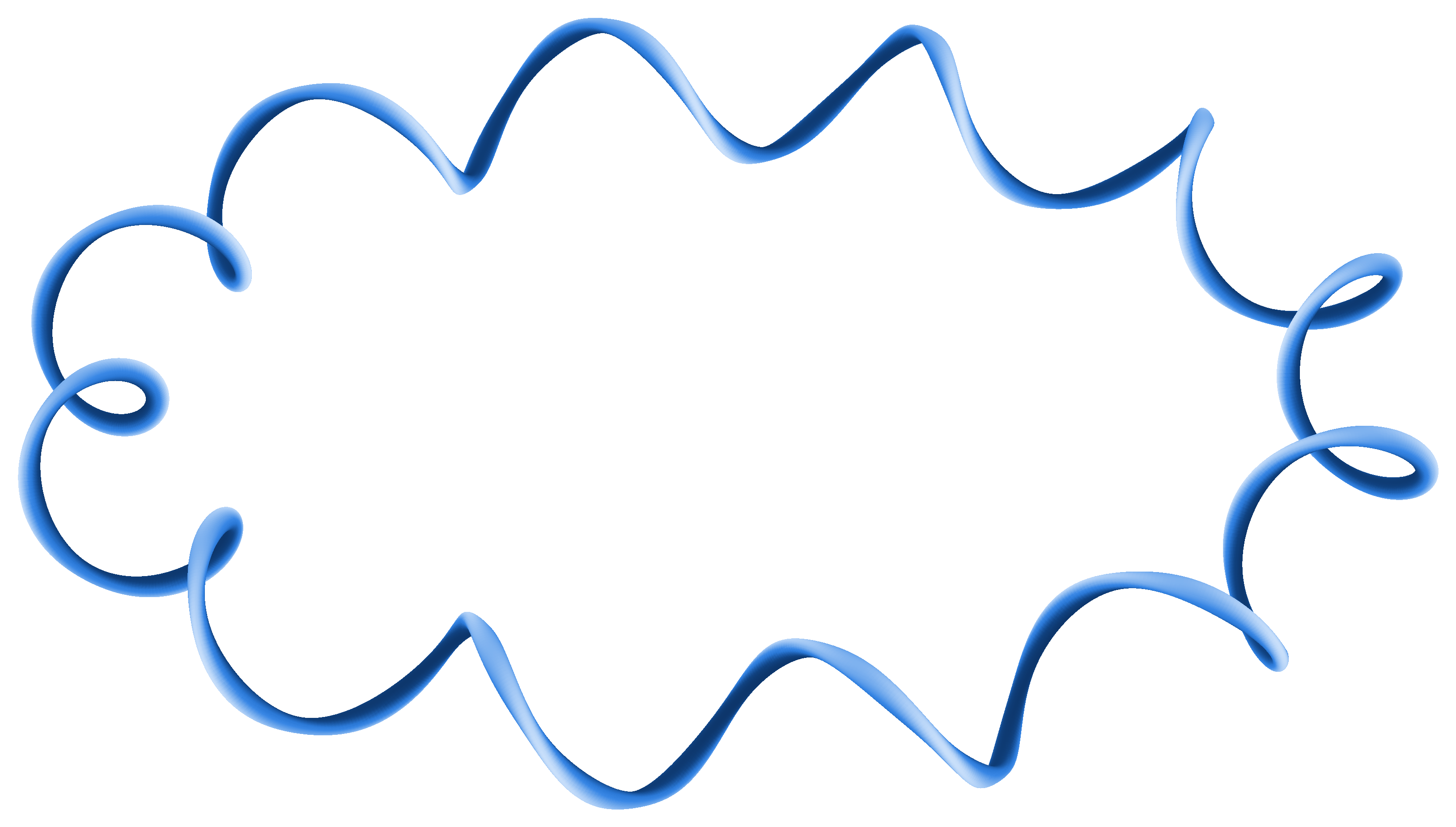}\hfill
\includegraphics[height=0.32\textwidth]{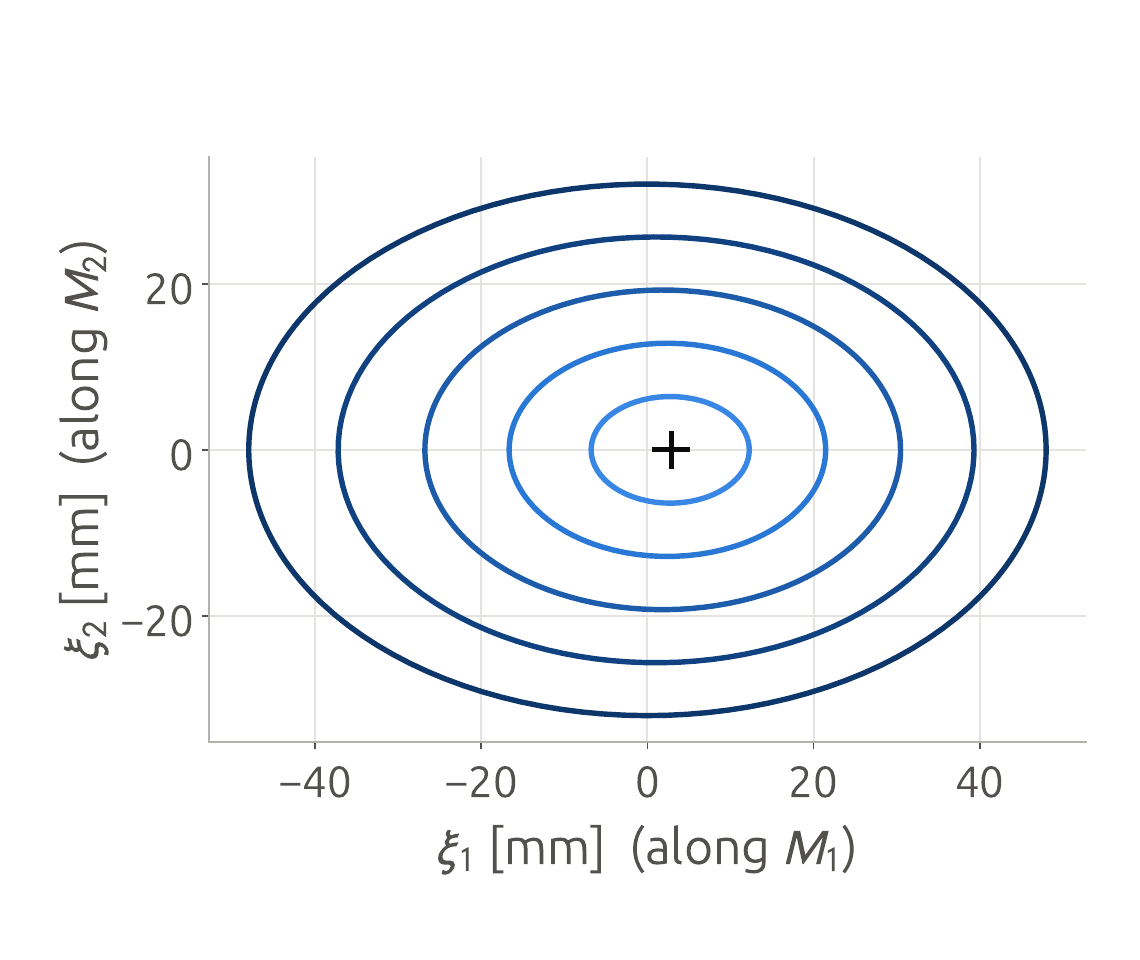}
\caption{A force-balanced vacuum \texttt{RMFEquilibrium} ($\NFP=12$, $L=M=N=8$; the $\NFP=12$
design of \S\ref{sec:application}). Left: the boundary, shaded by the relative variation of
$|\boldsymbol B|$ (a vacuum field scales linearly with the enclosed toroidal flux, so its absolute
value is arbitrary). Right: flux surfaces in one Bishop plane, plotted as $(\xi_1,\xi_2)$; the
cross marks the magnetic axis.}
\label{fig:equilibrium}
\end{figure}

Figure~\ref{fig:equilibrium} shows a force-balanced, essentially vacuum solution at $\NFP=12$
with $L=M=N=8$. Its nested surfaces are plotted directly as the unknowns $(\xi_1,\xi_2)$ in one
Bishop plane, and its normalized force residual is $1.38\times10^{-5}$.

\begin{figure}
\centering
\includegraphics[width=0.75\textwidth]{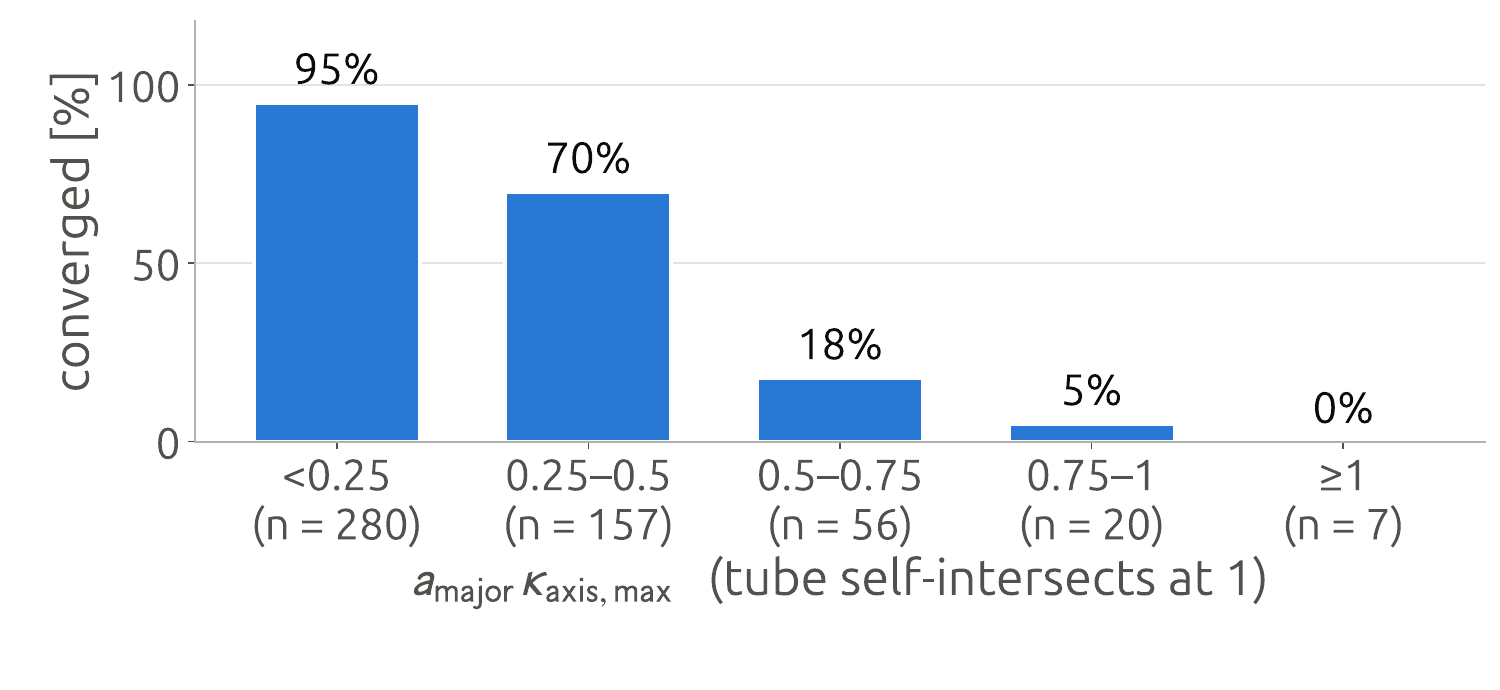}
\caption{Fraction of attempted solves that converge, binned by semi-major axis times the
maximum axis curvature. The tube self-intersects at 1.}
\label{fig:validity}
\end{figure}

The parametrization has a geometric limit. Where the tube reaches past the local radius of
curvature of the axis, $a\kappa_{\mathrm{axis}}\to1$, neighbouring cross-sections intersect and
\eqref{eq:tube} folds over. Figure~\ref{fig:validity} shows that this limit also predicts when
the solver fails: over all 520 attempted solves of \S\ref{sec:application}, the
fraction that converge falls from 95\,\% for $a\kappa_{\mathrm{axis,max}}<1/4$
to 0\,\% for $a\kappa_{\mathrm{axis,max}}\ge1$.

Finally, a fixed-boundary solution is physical only if its flux surfaces are nested, which
requires the Jacobian $\sqrt g$ to keep one sign. We evaluate $\sqrt g$ through the chain rule on
a grid four times finer than the solution in $\theta$ and $\zeta$, for $\rho\in[0.02,1]$. It
keeps one sign in 386 of the 386 designs that converge
again on a GPU re-solve, and in 7 of 7 converged design-loop
solves. DESC's built-in nestedness test reads $\xi_1,\xi_2$ as $R,Z$ and must not be used on
\texttt{RMFEquilibrium}.

\section{Application: a rotational-transform surrogate for preconceptual design}\label{sec:application}

The designs we study are rotating-ellipse tubes on the helical axis \eqref{eq:axis}. Each is
fixed by six parameters:
\begin{itemize}
\item the major radius $R_0$ and the helical amplitude $h_a$ of the axis;
\item the number of field periods $\NFP$;
\item the number $n$ of half-turns the ellipse makes per period, relative to the frame;
\item the semi-axes $a_1\ge a_2$ of the ellipse.
\end{itemize}
Given these, everything a preconceptual study needs except the rotational transform follows in
closed form. The volume of a tube that does not intersect itself is
$V=\pi a_1a_2L_{\mathrm{axis}}$, the effective major radius is $L_{\mathrm{axis}}/2\pi$, and the
mean minor radius $\bar a$, the elongation $a_1/a_2$ and the curvature measure
$a\kappa_{\mathrm{axis,max}}$ are algebraic. Only the transform requires an equilibrium solve.

We therefore train a neural network to learn the vacuum rotational transform at two-thirds of
the minor radius, $\iota_{2/3}$, from these six parameters; this is where the ISS04 scaling
evaluates the transform \citep{yamada2005iss04}. The trained network returns $\iota_{2/3}$ in
12\,$\mu$s, so the whole design is available at the cost of a function call.

This enables two uses. In inverse design, instead of scanning field periods and geometry with DESC
solves of 12--48\,s each, we grid over $\NFP$ and $n$, adjust the continuous parameters by
gradient descent until the predicted $\iota_{2/3}$ matches the target, and confirm with one DESC
solve. In scans without solves, $\iota_{2/3}$ is held fixed while the volume, the curvature
measure or the minor radius is optimized within engineering limits; the results are the geometric
inputs of a zero-dimensional ledger~\citep{SaportaKatz2026ClassD}, at a cost per point comparable
to that of the ledger itself.

The training set is 520 DESC solves at $L=M=N=8$ with parameters drawn from a Sobol sequence
\citep{sobol1967} (3.4 GPU-hours), of which 387 converged; a second pass reproduces 386 of their
labels to within 0.09. The 41 that lie past the wrap of \S\ref{sec:iota-frame} carry
frame-relative labels, so all claims are restricted to axes tilted less than $60^\circ$ from the
toroidal direction ($x<\sqrt3$). A multilayer perceptron with two hidden layers of 64 units
\citep{paszke2019pytorch} takes five scale-invariant features: $\NFP$, $\ln(R_0/\bar a)$,
$h_a/R_0$, the shaping $(a_1-a_2)/(a_1+a_2)$ and its product with $n$. Of the configurations, 310
train it and 77 are held out, 66 of them in scope.

On the in-scope held-out designs ($\iota=0.23$ to 21) the network reaches an RMSE of 0.73 and
$R^2=0.977$, against 0.93 for a cubic polynomial, 0.63 for a linear fit and 0.71 for first-order
quasisymmetric near-axis theory (pyQSC, $\bar\eta$ fitted to the boundary elongation;
\citealt{garren1991,landreman2019,pyqsc}), which ties the ellipse to the curvature frame and
expands about the axis. At low transform, $\iota_{2/3}\le5$ (37 designs), the network's RMSE is
0.32 and near-axis theory has no skill ($R^2=0.01$). The training error, 0.11, matches the label
noise, 0.10 (the RMS change from $L=8$ to $L=12$ in ten held-out designs, nearly all of it from
one of them).

\begin{figure}
\centering
\includegraphics[width=0.6\textwidth]{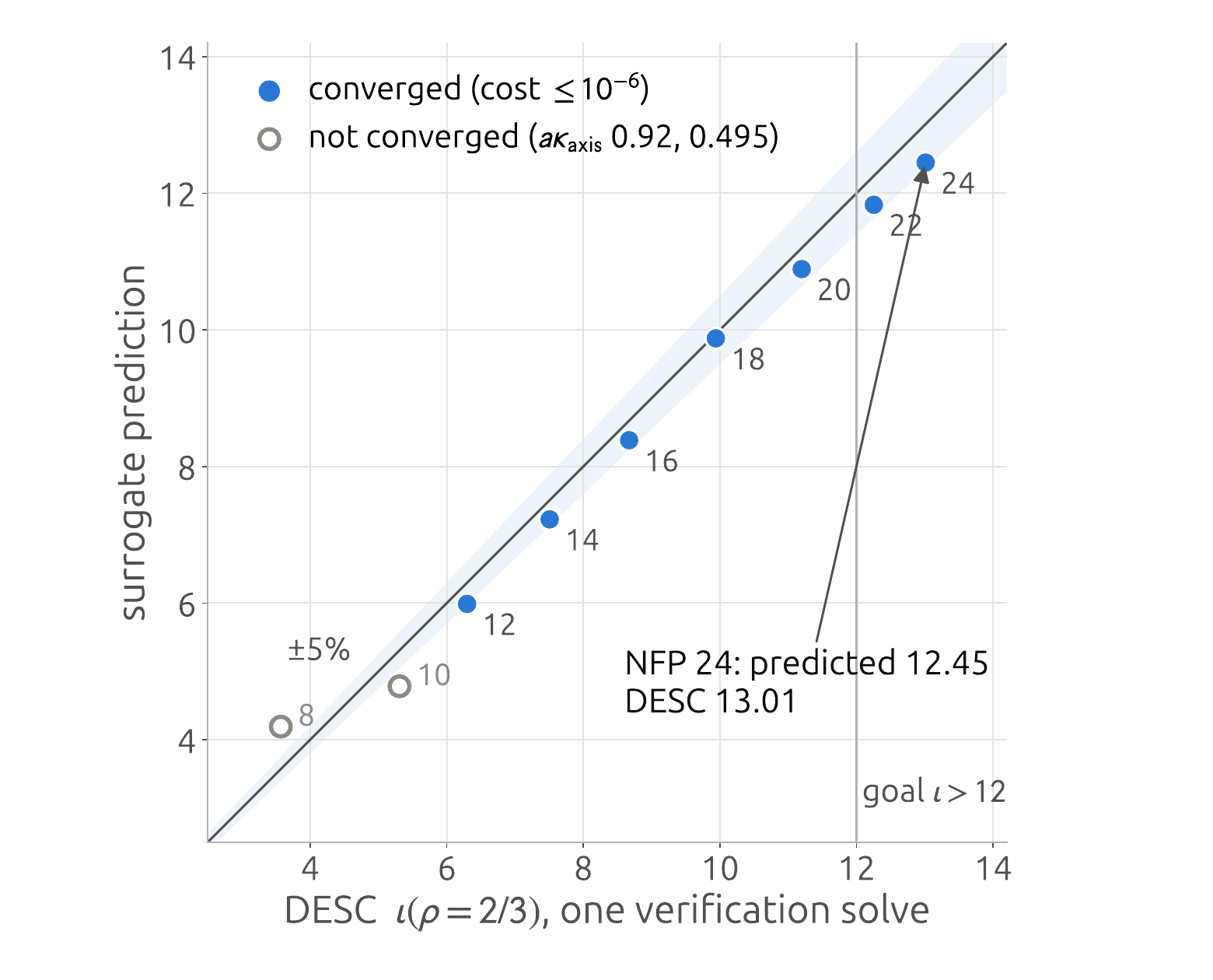}
\caption{Best design at each even $\NFP$: surrogate prediction and DESC result.}
\label{fig:closedloop}
\end{figure}

As an example, we search the training box for $\iota_{2/3}>12$ with $\bar a\ge40$\,mm, elongation
$a_1/a_2\le1.5$ and $x\le1.70$. For each even $\NFP$ from 8 to 24, a grid search and gradient
refinement evaluate the surrogate $1.08\times10^{7}$ times in seconds on a CPU, and the best
design is solved once with DESC (figure~\ref{fig:closedloop}). Seven of the nine solves converge,
all within 5\,\% of the prediction; one failure ($a\kappa_{\mathrm{axis}}=0.92$) lies near the
self-intersection limit of figure~\ref{fig:validity}, the other ($0.50$) does not. The best design
($\NFP=24$, $n=4$, $R_0=2.34$\,m, $h_a=150$\,mm, semi-axes 72.8\,$\times$\,48.6\,mm) reaches
$\iota=13.01$ against a predicted 12.45 and changes by only $1.63\times10^{-4}$ at $L=M=N=12$.

\section{Discussion and conclusions}\label{sec:discussion}

Writing a helical tube in the rotation-minimizing frame of its axis moves the torsion out of the
Fourier spectrum and into the frame: a circular tube on a helical axis becomes one mode, and
DESC's residual, those objectives that need at most second derivatives of the geometry, and
automatic differentiation are reused through a closed-form chain rule, verified against finite
differences, DESC's vacuum field and the geometric-phase limit.

Cheap solves make twisted designs cheap to learn. A surrogate trained on a few GPU-hours of solves
gives, with the closed-form geometry, every geometric input a preconceptual ledger needs in
microseconds, so twisted configurations can enter the earliest stage of a design study, with DESC
confirming the designs that pass.

Some limitations remain. All results are vacuum, fixed-boundary equilibria, and fixed-boundary
DESC assumes nested surfaces. The chain rule stops at second order, so quantities that need third
derivatives, such as the triple-product quasisymmetry error, are not yet correct. The Boozer
transform used with the frame is in error by $\iota\omega$ when $\omega\neq0$, which affects
Boozer-based quasisymmetry and omnigenity measures; it should be replaced by the consistent
transform of the \texttt{generalized-toroidal} branch. The surrogate covers only axes tilted less
than $60^\circ$ from the toroidal direction ($x<\sqrt3$).

For the surrogate, the next steps are wrap-aware labels and features to extend it past $\sqrt3$, a
tube-validity constraint in the search, and active learning at the edges of the training box,
where the best design lies.

The transform is only the first requirement of a twisted design. A design worth building also
needs an optimized magnetic field, stability at positive $\beta$, and flux surfaces that stay
intact, and none of these has been addressed here.

\emph{Optimized field.} Quasi-helical symmetry is the natural target for a strongly helical axis
\citep{nuhrenberg1988}, but some of the measures DESC uses for it need third derivatives of the
geometry or the Boozer transform, and neither is yet correct in the frame. The results here give
the transform of a twisted design but not the quality of its confinement. The designs selected by
the surrogate are chosen for transform alone, and their confinement has not been evaluated.

\emph{Positive $\beta$ and stability.} All equilibria here are vacuum. With pressure, the magnetic
axis shifts and the transform changes, and whether the frame, which is fixed to the prescribed
axis, stays a good description has not been tested. The Mercier criterion and the magnetic well
are computed through the chain rule (\S\ref{sec:implementation}), so local stability can be
checked and included in an optimization once finite-$\beta$ equilibria are solved; a magnetic well
is not guaranteed for these designs, and ballooning stability needs separate study.

\emph{Islands.} High transform means many low-order rational surfaces inside the plasma, each a
possible site of magnetic islands. DESC, like VMEC, assumes nested flux surfaces: a solution whose
Jacobian keeps one sign (\S\ref{sec:verification}) is nested by construction, not shown to be
nested in the field it describes. Whether a twisted design keeps good surfaces, especially at
finite $\beta$, needs a code that does not assume nesting, such as SPEC \citep{hudson2012spec}, in
which the plasma is divided into regions of relaxed MHD separated by ideal interfaces, and islands
and chaotic field lines can form between the interfaces. The cylindrical boundary that we export
(\S\ref{sec:implementation}) can serve as SPEC's boundary when the tube is single-valued in
$\phi$; for tubes that fold back in $\phi$, an island-resolving code would need an axis-following
representation as well.

\end{document}